\documentclass[aps,prd,twocolumn,a4paper,superscriptaddress,floatfix]{revtex4-1}
\usepackage{graphicx}
\usepackage{hyperref}
\usepackage{amssymb}
\usepackage{natbib}
\usepackage{color}
\usepackage[dvipsnames]{xcolor}
\usepackage{amsmath}
\begin{document}
\newcommand{\be}{\begin{equation}}
\newcommand{\ee}{\end{equation}}
\newcommand{\bq}{\begin{eqnarray}}
\newcommand{\eq}{\end{eqnarray}}
\newcommand{\bw}{\begin{widetext}}
\newcommand{\ew}{\end{widetext}}
\newcommand{\bsq}{\begin{subequations}}
\newcommand{\esq}{\end{subequations}}
\newcommand{\bc}{\begin{center}}
\newcommand{\ec}{\end{center}}

\newcommand\lsim{\mathrel{\rlap{\lower4pt\hbox{\hskip1pt$\sim$}}
 	\raise1pt\hbox{$<$}}}
\newcommand\gsim{\mathrel{\rlap{\lower4pt\hbox{\hskip1pt$\sim$}}
 	\raise1pt\hbox{$>$}}}

\def\app#1#2{%
  \mathrel{%
    \setbox0=\hbox{$#1\sim$}%
    \setbox2=\hbox{%
      \rlap{\hbox{$#1\propto$}}%
      \lower1.1\ht0\box0%
    }%
    \raise0.25\ht2\box2%
  }%
}
\def\approxprop{\mathpalette\app\relax}

\title{Relativistic Tensor Virial Theorem in FLRW Spacetimes}
\author{P. P. Avelino}
\email{pedro.avelino@astro.up.pt}
\affiliation{Departamento de Física e Astronomia, Faculdade de Ci\^encias, Universidade do Porto, Rua do Campo Alegre, 4169-007 Porto, Portugal}
\affiliation{Instituto de Astrof\'{\i}sica e Ci\^encias do Espa\c co, CAUP, Rua das Estrelas, 4150-762 Porto, Portugal}
\author{S. R. Pinto}
\email{samuel.pinto@astro.up.pt}
\affiliation{Departamento de Física e Astronomia, Faculdade de Ci\^encias, Universidade do Porto, Rua do Campo Alegre, 4169-007 Porto, Portugal}
\affiliation{Instituto de Astrof\'{\i}sica e Ci\^encias do Espa\c co, CAUP, Rua das Estrelas, 4150-762 Porto, Portugal}

\begin{abstract}

We derive a relativistic tensor virial identity for spatially localized systems with negligible self-gravity in a spatially flat Friedmann-Lemaître-Robertson-Walker spacetime, explicitly accounting for the effects of cosmological expansion. By averaging this identity over time, we obtain a cosmological tensor virial theorem: the time-averaged integrated spatial stresses vanish in the long-time limit  for systems that remain confined within a bounded physical region, have bounded total energy, and satisfy the dominant energy condition, without requiring stationarity or periodicity. We also establish sufficient conditions under which
the boundedness of the total energy follows from
finite initial energy, spatial confinement, and
the dominant energy condition. We illustrate these results using spherical Nambu-Goto $p$-branes, highlighting the distinction between configurations satisfying the virial theorem and those whose physical extent grows with the cosmological expansion and which can sustain a negative pressure. 
Our results imply that the internal dynamics of
systems with negligible self-gravity satisfying
the cosmological tensor virial theorem cannot
generate the sustained negative pressure required
to account for dark energy.
	
\end{abstract}
\date{\today}
\maketitle

\section{Introduction \label{Intro}}

Since the discovery of the accelerated expansion of the Universe \cite{Riess:1998cb,Perlmutter:1998np}, increasingly precise cosmological observations have significantly improved our understanding of its energy budget \cite{Planck:2018vyg,Brout:2022vxf,DES:2024jxu,DESI:2025zgx}. These observations indicate that dark energy and dark matter dominate the present energy budget of the Universe, with baryonic matter and radiation accounting for only a relatively small fraction of the total \cite{Planck:2018vyg,Cortes:2026}. With the exception of dark energy, these components can, to a good approximation, be modeled on cosmological scales as fluids consisting of point particles.

The von Laue condition (see~\cite{Laue:1911} for the original derivation and~\cite{Avelino:2018qgt,Giulini:2018tuw,Ferreira:2020fma,Avelino:2024pcl,Pinto:2025plg} for complementary analyses) requires that the
volume-integrated spatial stresses of a static,
compact object with negligible self-gravity vanish. Physically, this reflects the global balance of internal stresses in isolated, static matter configurations. A well-known example is the proton, which exhibits positive internal pressure near its center and negative pressure at larger radii~\cite{Polyakov:2002yz, Polyakov:2018zvc,Shanahan:2018nnv,Burkert:2018bqq}. The von Laue condition is also satisfied by configurations with arbitrary baryon number in the Skyrme model~\cite{Skyrme:1961vq, GarciaMartin-Caro:2023toa}.

In a cosmological context, the von Laue condition
ensures that stable, static, compact objects with
negligible self-gravity contribute to the cosmic
energy budget as pressureless matter when at rest
with respect to the cosmological background. More generally, in three spatial dimensions, a fluid
composed of such objects with an isotropic velocity
distribution has an equation of state parameter
$w=p/\rho$ in the range $0\leq w\leq 1/3$ (see, e.g., \cite{Avelino:2025lki}), where
$\rho$ and $p$ are the proper energy density and
pressure of the fluid, respectively. Such objects cannot, therefore, account for dark energy. Similar conclusions apply to stable, self-gravitating compact objects~\cite{Avelino:2023rac,Mistele:2023fds,Gaur:2023hmk,Dahal:2023hzo}.

The von Laue condition is recovered as the static limit
of a more general relation, the relativistic tensor
virial identity. Its classical counterpart is well
established in Newtonian mechanics, particularly in
the study of self-gravitating systems
\cite{Parker:1954,chandrasekhar1969ellipsoidal,
collins1978virial}.
In Minkowski spacetime, the relativistic tensor virial
identity follows directly from energy-momentum
conservation and relates the volume-integrated spatial
stresses to the second time derivative of the
second-moment tensor of the energy density.
The corresponding relativistic tensor virial theorem
establishes that, under suitable conditions, the
time-averaged volume-integrated spatial stresses vanish
without requiring static equilibrium (see
Refs.~\cite{landau1975classical,Gaite:2013virial}
for the scalar formulation of the relativistic virial
theorem).
Although the terms ``virial identity'' and ``virial
theorem'' are sometimes used interchangeably, the
distinction between them is central to the analysis
presented in this work.

The interplay between cosmological expansion and the internal dynamics of localized systems has been studied using virial relations in both Newtonian and relativistic settings. In the Newtonian regime, the Layzer-Irvine equation relates the evolution of the kinetic and gravitational potential energies of matter inhomogeneities in an expanding Universe \cite{1961PhDT.........2I,1963ApJ...138..174L} (see also \cite{Avelino:2011zx}). Tensor virial relations have been used to investigate the effects of a cosmological constant or more general dark energy models on the equilibrium of self-gravitating systems \cite{Nowakowski_2002,Balaguera_Antol_nez_2006,Balaguera_Antol_nez_2007}. Relativistic virial relations have also been derived for spherically symmetric systems in a cosmological background \cite{Meyer:2012,Javadinezhad:2016}. Our focus here is on generic spatially localized relativistic systems with negligible self-gravity.

In this paper, we derive a relativistic tensor virial identity in a spatially flat Friedmann-Lema\^itre-Robertson-Walker (FLRW) spacetime, neglecting perturbations to the background geometry. We then obtain the corresponding cosmological tensor virial theorem and establish sufficient conditions under which the time-averaged volume-integrated spatial stresses vanish in the long-time limit, without requiring stationarity or periodicity. We also establish sufficient conditions for the
boundedness of the total energy in an FLRW background. Finally, we consider spherical Nambu-Goto $p$-branes~\cite{Vilenkin:2000jqa,Avelino_2009,Sousa:2011ew} to illustrate both the cosmological tensor virial identity and the conditions under which the corresponding theorem holds. We also discuss the implications of our results for the nature of dark energy.

Throughout this work, we consider spacetimes with $N$ spatial dimensions, adopt the metric signature $(-,+,\ldots,+)$, and use units in which $c=1$. The Einstein summation convention is assumed. Unless otherwise stated, Greek indices run from $0$ to $N$, and Latin indices run from $1$ to $N$, except for the
worldvolume indices $a,b,c$, which run from $0$ to $p$,
where $p$ is the spatial dimensionality of the brane.

\section{Virial Identity and Theorem}
\label{VI}

In classical mechanics, the scalar virial identity follows directly from the second time derivative of the scalar moment of inertia $I$ \cite{goldstein2002classical, collins1978virial,
chandrasekhar1969ellipsoidal}. For a system of $\mathcal N$ point particles
with masses $m_i$ and position vectors $\vec r_i$, the scalar moment of inertia about the origin is defined as
\begin{equation}
I=\sum_{i=1}^{\mathcal N} m_i|\vec r_i|^2
=\sum_{i=1}^{\mathcal N} m_i\,\vec r_i\cdot\vec r_i\,.
\end{equation}
Taking the second time derivative of $I$ and using Newton's second law
yields the scalar virial identity
\begin{equation}
2K+W=\frac{1}{2}\frac{d^2 I}{dt^2}\,, \label{svi}
\end{equation}
where the total kinetic energy $K$ and the virial $W$ of the net forces are defined, respectively, as
\begin{eqnarray}
K&=&\frac{1}{2}\sum_{i=1}^{\mathcal N} m_i\,\vec v_i\cdot\vec v_i\,,\\
W&=&\sum_{i=1}^{\mathcal N} \vec F_i\cdot\vec r_i\,.
\end{eqnarray}
Here, $\vec v_i$ and $\vec F_i$ denote the velocity and the net force acting on the $i$-th particle, respectively. The scalar virial identity can also be obtained by taking the trace of the tensor virial identity, which relates the second time derivative of the second-moment tensor of the mass distribution to the kinetic-energy tensor and the symmetrized moments of the forces acting on the particles (see \cite{chandrasekhar1969ellipsoidal,collins1978virial} for further details).

For a bound system in classical mechanics, if the time average of $d^2I/dt^2$ vanishes, the scalar virial identity [Eq. \eqref{svi}] yields the scalar virial theorem \cite{goldstein2002classical}, which states that
\begin{equation}
2\langle K\rangle+\langle W\rangle=0\,,
\end{equation}
where $\langle\cdots\rangle$ denotes a time average over 
the time interval $[t_0,t_0+\Delta t]$:
\begin{equation}
\langle\mathcal{V}\rangle 
=\frac{1}{\Delta t}\int_{t_0}^{t_0+\Delta t}
\mathcal{V}(t)\,dt\,.
\label{eq10}
\end{equation}

In relativistic mechanics, for systems in which gravitational effects can be neglected, the tensor virial identity can be formulated in an $(N+1)$-dimensional Minkowski spacetime. We adopt this general formulation to keep the dimensional dependence explicit and accommodate applications in which the number of spatial dimensions differs from three. The corresponding line element is
\begin{equation}
ds^2 = -dt^2 + \delta_{ij} dx^i dx^j\,,
\label{Minkowski_metric}
\end{equation}
where $t$ and $x^i$ denote the time and spatial Cartesian coordinates, respectively, and $\delta_{ij}$ is the Kronecker delta.

The relativistic tensor virial identity follows from energy-momentum conservation,
\begin{equation}
\nabla_\nu T^{\mu \nu} = 0\,,
\label{Conservation_EMT}
\end{equation}
where $T^{\mu\nu}$ is the energy-momentum tensor and $\nabla_\nu$ denotes the covariant derivative with respect to the spacetime coordinates $x^\nu$, which reduces to the partial derivative $\partial_\nu$ in Minkowski spacetime. For a spatially bounded system contained within a fixed spatial volume $\Sigma$, we define the relativistic second-moment tensor of the energy density as
\begin{equation}
\mathcal I^{ij}=\int_\Sigma \rho\,x^i x^j\,d^Nx\,,
\end{equation}
where $\rho\equiv -{T^{0}}_{0}$ is the energy density in the chosen inertial frame. This tensor is the relativistic counterpart of the second-moment tensor of the mass distribution in classical mechanics. 

Assuming that the energy-momentum tensor vanishes in a neighborhood of the boundary of
the spatial volume $\Sigma$, energy-momentum
conservation yields the relativistic tensor
virial identity
\begin{equation}
2\int_\Sigma T^{ij}\,d^Nx = \frac{d^2 {\mathcal I}^{ij}}{dt^2}\,,
\label{VTT_Minkowski}
\end{equation}
upon integration by parts. Equation \eqref{VTT_Minkowski} is a spatial tensor relation, covariant under spatial rotations.

In a Minkowski background, the relativistic tensor virial identity is closely related to the von Laue condition \cite{Laue:1911,Avelino:2018qgt,Giulini:2018tuw,Ferreira:2020fma,Avelino:2024pcl,Pinto:2025plg}. For a static, spatially localized system, the von Laue condition takes the form
\begin{equation}
\int_\Sigma T^{ij}\,d^Nx = 0\,,\label{Von_Laue_Standard}
\end{equation}
thus ensuring that the 
total energy-momentum of the system, $P^\mu = \int_\Sigma T^{\mu 0} d^Nx$, transforms as a vector under Lorentz transformations. This condition follows directly from the relativistic tensor virial identity [Eq. \eqref{VTT_Minkowski}], since the relativistic second-moment tensor ${\mathcal I}^{ij}$ of the energy density is time independent for a static system, causing the right-hand side of Eq. \eqref{VTT_Minkowski} to vanish.

For a time-dependent system, temporal averaging of
Eq.~\eqref{VTT_Minkowski} over a finite interval $\Delta t$ yields
\begin{equation}
    2\left\langle\int_\Sigma  T^{ij} \ d^Nx\right\rangle = \frac{1}{\Delta t}\left[\frac{d \,\mathcal I^{ij}}{dt}\right]^{t_0+\Delta t}_{t_0}\,.
    \label{VTT_Minkowski_Time_Averaged}
\end{equation}
For a strictly periodic system, averaging over exactly one period makes the boundary term vanish, yielding
\begin{equation}
\left \langle\int_\Sigma  {T^i}_j  \, d^Nx \right\rangle= 0\,. 
\label{Von_Laue_Time_Averaged}
\end{equation}
Here, we have taken into account that
${T^{i}}_j=\delta_{jk}T^{ik}$,
as follows from the components of the Minkowski metric [Eq. \eqref{Minkowski_metric}].

More generally, the boundary term in Eq. \eqref{VTT_Minkowski_Time_Averaged} tends to zero in the $\Delta t\to\infty$ limit, provided that the first time derivative of the second-moment tensor $d\mathcal{I}^{ij}/dt$ remains bounded. This condition is satisfied if the system has finite total energy, remains confined to a fixed, bounded spatial region, and satisfies the dominant energy condition. To see this explicitly, energy-momentum conservation, together with the absence of boundary flux, gives
\begin{equation}
\frac{d\mathcal I^{ij}}{dt}=\int_\Sigma \left(T^{0i}x^j+T^{0j}x^i\right)d^Nx\,.
\label{Minkowski_flux}
\end{equation} 

If the dominant energy condition holds, then $|T^{0i}|\leq T^{00}$ in the chosen inertial frame (see \cite{Kontou:2020bta} for a review of energy conditions). In the absence of energy flux through the boundary
of $\Sigma$, the total energy
$E=\int_\Sigma\rho\,d^Nx$ is conserved.
Hence, for a system that remains confined within
a distance $R$ from the origin,
\begin{equation}
\left|\frac{d\,\mathcal I^{ij}}{dt}\right|
\leq 2RE\,. \label{Relation_dotI_RE}
\end{equation}
The time-averaged tensor virial identity [Eq. \eqref{VTT_Minkowski_Time_Averaged}] therefore implies
\begin{eqnarray}
\left|\left \langle\int_\Sigma  T^{ij}d^Nx\right \rangle\right| &\leq& \frac{1}{2\Delta t} \left( \left|\frac{d\mathcal I^{ij}}{dt}(t_0+\Delta t)\right| + \left|\frac{d\mathcal I^{ij}}{dt}(t_0)\right| \right)\nonumber \\
&\leq&\frac{2RE}{\Delta t}\,.
\end{eqnarray}
Thus, without requiring stationarity or periodicity, we obtain the relativistic tensor virial theorem in the long-time limit:
\begin{equation}
\lim_{\Delta t\to\infty}\left \langle\int_\Sigma
{T^i}_j\,d^Nx\right\rangle=0\,.
\label{Von_Laue_Time_Averaged_LTL}
\end{equation}

\section{Cosmological Tensor Virial Identity and Theorem \label{CTVI}}

We now extend the relativistic tensor virial identity derived in the previous section to a spatially flat FLRW spacetime. Unlike in Minkowski spacetime, the total energy of a spatially localized system is not, in general, conserved, even in the absence of energy flux through its boundary. As we shall see, this difference is important when establishing the corresponding cosmological tensor virial theorem. 

\subsection{Energy-momentum conservation}

The line element of a spatially flat FLRW spacetime is
\begin{equation}
    ds^2=-dt^2+a^2(t)\delta_{ij} dq^i dq^j\,.\label{FLRWmetric}
\end{equation}
Here, $t$ is the cosmic time, $a(t)$ is the scale factor, and $q^i$ are comoving Cartesian coordinates. The corresponding physical Cartesian coordinates are $x^i=a(t)q^i$. The nonvanishing Christoffel symbols are
\begin{equation}
\Gamma^0_{ij}=a\dot{a}\delta_{ij}\,,
\qquad
\Gamma^i_{0j}=\Gamma^i_{j0}=H\delta^i_j\,,
\label{Connections}
\end{equation}
where a dot denotes a derivative with respect to cosmic time and $H\equiv\dot a/a$ is the Hubble parameter.

Using the Christoffel symbols given in Eq. \eqref{Connections}, the temporal and spatial components of energy-momentum conservation [Eq. \eqref{Conservation_EMT}] can be written, respectively, as
\begin{equation}
\partial_0\rho+NH\rho+HT^k{}_k
+\partial_k T^{0k}=0\,,
\label{eq:FLRW_energy_conservation}
\end{equation}
and
\begin{equation}
\partial_0 T^{0i}+(N+2)HT^{0i}
+\partial_k T^{ik}=0\,.
\label{eq:FLRW_momentum_conservation}
\end{equation}
Here, the components of the energy-momentum tensor are expressed in the coordinates $(t,q^i)$, $\rho\equiv -{T^0}_0$ is the energy density measured by comoving observers, ${T^k}_k=a^2\delta_{ij}T^{ij}$ is the spatial trace of the energy-momentum tensor, and $\partial_0$ denotes a partial time derivative at fixed comoving coordinates.

At each cosmic time $t$, let $\Sigma$ be a spatial region enclosing the system, chosen such that the energy-momentum tensor vanishes in a neighborhood of its boundary. This ensures that all boundary terms arising from spatial integrations by parts and time derivatives of spatial integrals vanish.
The total energy of the system, measured by comoving observers, is
\begin{equation}
E(t)=\int_\Sigma \rho\,d^Nx
=a^N\int_\Sigma \rho\,d^Nq\,,
\label{eq:FLRW_total_energy}
\end{equation}
where $d^Nx=a^N d^Nq$ is the physical volume element. Differentiating Eq.~(\ref{eq:FLRW_total_energy}) with
respect to cosmic time and using
Eq.~(\ref{eq:FLRW_energy_conservation}), we obtain
\begin{align}
\frac{dE}{dt}
&=a^N\int_\Sigma
\left(\partial_0\rho+NH\rho\right)d^Nq
\nonumber\\
&=-a^N\int_\Sigma
\left(\partial_k T^{0k}+HT^k{}_k\right)d^Nq
\nonumber\\
&=-H\int_\Sigma T^k{}_k\,d^Nx\,,
\label{eq:FLRW_energy_evolution}
\end{align}
where the last equality follows from the absence of energy flux through the boundary of $\Sigma$. In an expanding universe, the total energy of the
system decreases or increases depending on whether
the integral of the spatial trace $T^k{}_k$ is positive or negative, respectively. Unlike in Minkowski spacetime, finite initial energy does not, therefore, guarantee that the total energy remains bounded throughout the evolution.

\subsection{Cosmological tensor virial identity}

To derive the cosmological tensor virial identity,
we take the spatial divergence of
Eq.~(\ref{eq:FLRW_momentum_conservation}), obtaining
\begin{equation}
\partial_k\partial_m T^{km}
=-\left[\partial_0+(N+2)H\right]
\partial_k T^{0k}\,.
\label{eq:FLRW_momentum_divergence}
\end{equation}
Using Eq.~(\ref{eq:FLRW_energy_conservation}) to
eliminate $\partial_k T^{0k}$ then yields
\begin{align}
\partial_k\partial_m T^{km}
={}&\left[\partial_0+(N+2)H\right]
\left(\partial_0+NH\right)\rho
\nonumber\\
&+\left[\partial_0+(N+2)H\right]
\left(HT^k{}_k\right)\,.
\label{eq:FLRW_double_divergence}
\end{align}

On hypersurfaces of constant cosmic time, the scale factor is spatially constant and the spatial covariant derivatives associated with the induced metric reduce to partial derivatives in comoving Cartesian coordinates. Using the symmetry of the energy-momentum tensor and the relation
\begin{equation}
\partial_m\partial_k(q^i q^j)
=\delta^i_k\delta^j_m+\delta^j_k\delta^i_m\,,
\end{equation}
we obtain, upon integrating by parts twice,
\begin{align}
2\int_\Sigma T^{ij}a^N d^Nq
&=\int_\Sigma T^{km}
\partial_m\partial_k(q^i q^j)a^N d^Nq
\nonumber\\
&=\int_\Sigma
\left(\partial_k\partial_m T^{km}\right)
q^i q^j a^N d^Nq\,.
\label{eq:FLRW_integration_by_parts}
\end{align}
Substituting Eq.~(\ref{eq:FLRW_double_divergence})
into Eq.~(\ref{eq:FLRW_integration_by_parts}) yields
the cosmological tensor virial identity in comoving
coordinates:
\begin{widetext}
\begin{equation}
2\int_\Sigma T^{ij}a^N d^Nq
=\int_\Sigma
\left[
\left(\partial_0+(N+2)H\right)
\left(\partial_0+NH\right)\rho
+\left(\partial_0+(N+2)H\right)
\left(HT^k{}_k\right)
\right]q^i q^j a^N d^Nq\,.
\label{eq:FLRW_virial_comoving}
\end{equation}
\end{widetext}

To express this identity in physical coordinates,
we define the second-moment tensors of the energy
density and of the trace of the energy-momentum
tensor, respectively, as
\begin{equation}
\mathcal I^{ij}=\int_\Sigma \rho x^i x^j\,d^Nx\,,
\qquad
\mathcal J^{ij}=\int_\Sigma T x^i x^j\,d^Nx\,,
\label{eq:FLRW_second_moments}
\end{equation}
where $T\equiv T^\mu{}_\mu=-\rho+T^k{}_k$.
Using $x^i=aq^i$ and $d^Nx=a^N d^Nq$, these tensors
can also be written as
\begin{align}
\mathcal I^{ij}&=a^{N+2}\int_\Sigma
\rho q^i q^j\,d^Nq\,,
\nonumber\\
\mathcal J^{ij}&=a^{N+2}\int_\Sigma
T q^i q^j\,d^Nq\,.
\label{eq:FLRW_second_moments_comoving}
\end{align}
The factor $a^{N+2}$ accounts for the time dependence
of both the physical coordinates and the physical
volume element.

Taking into account that ${T^k}_k=T+\rho$, we can write
\begin{align}
\left(\partial_0+NH\right)\rho+HT^k{}_k
={}&\left[\partial_0+(N+2)H\right]\rho
\nonumber\\
&-H\rho+HT\,.
\end{align}
Using this relation together with the identity
\begin{equation}
\partial_0\left(a^{N+2}f\right)
=a^{N+2}\left[\partial_0+(N+2)H\right]f\,,
\end{equation}
valid for any differentiable function $f(t,\vec q)$, Eq.~(\ref{eq:FLRW_virial_comoving}) can be expressed in the simpler form
\begin{equation}
2a^2\int_\Sigma T^{ij}\,d^Nx
=\frac{d}{dt}
\left(
\dot{\mathcal I}^{ij}-H \mathcal I^{ij}+H \mathcal J^{ij}
\right)\,.
\label{eq:FLRW_virial_identity}
\end{equation}
Equation~\eqref{eq:FLRW_virial_identity} is the cosmological counterpart of the relativistic tensor virial identity derived in Section~\ref{VI}. The terms involving $H$ account for the effects of cosmological expansion and introduce a dependence on the second-moment tensor of the trace of the energy-momentum tensor. In the Minkowski limit, $H=0$, the scale factor is constant and can be set to unity, thus recovering Eq.~\eqref{VTT_Minkowski}.

\subsection{Cosmological tensor virial theorem}

To establish the cosmological tensor virial theorem,
we average Eq.~(\ref{eq:FLRW_virial_identity}) over
a time interval $\Delta t$. Defining
\begin{equation}
\mathcal B^{ij}\equiv\dot{\mathcal I}^{ij}-H \mathcal I^{ij}+H \mathcal J^{ij}\,,
\label{eq:FLRW_boundary_tensor}
\end{equation}
we obtain
\begin{equation}
2\left\langle a^2\int_\Sigma T^{ij}\,d^Nx
\right\rangle
=\frac{1}{\Delta t}
\left[\mathcal B^{ij}\right]_{t_0}^{t_0+\Delta t}\,.
\label{eq:FLRW_averaged_virial_identity}
\end{equation}
The time-averaged integrated spatial stresses
therefore vanish if the values of $\mathcal B^{ij}$ at the
endpoints of the averaging interval coincide.
More generally, if $\mathcal B^{ij}$ remains bounded,
the right-hand side vanishes in the long-time limit.

Consider first a de Sitter spacetime, for which $H$
is constant. If the system is periodic in time when
described in physical coordinates, then $\mathcal I^{ij}$,
$\mathcal J^{ij}$, and consequently $\mathcal B^{ij}$ share the same periodicity. Averaging over one complete period therefore yields
\begin{equation}
\left\langle\int_\Sigma T^i{}_j\,d^Nx
\right\rangle=0\,,
\label{eq:FLRW_periodic_virial_theorem}
\end{equation}
where we have used the relation
${T^i}_j=a^2\delta_{jk}T^{ik}$.

To establish more general sufficient conditions for
the cosmological tensor virial theorem, without
requiring periodicity or a constant Hubble parameter,
we express $\mathcal B^{ij}$ in terms of the physical momentum
density. Differentiating the expression for $\mathcal I^{ij}$ in Eq.~(\ref{eq:FLRW_second_moments_comoving}) with
respect to cosmic time gives
\begin{equation}
\dot{\mathcal{I}}^{ij}
=a^{N+2}\int_\Sigma
\left[\partial_0\rho+(N+2)H\rho\right]
q^i q^j\,d^Nq\,.
\end{equation}
Using Eq.~(\ref{eq:FLRW_energy_conservation})
and taking into account that $T^k{}_k=T+\rho$,
we obtain
\begin{align}
\dot{\mathcal{I}}^{ij}
={}&-a^{N+2}\int_\Sigma
\partial_k T^{0k}q^i q^j\,d^Nq
\nonumber\\
&+H \mathcal I^{ij}-H \mathcal J^{ij}\,.
\end{align}
Integrating by parts and expressing the result
in physical coordinates then yields
\begin{equation}
\dot{\mathcal{I}}^{ij}
=\int_\Sigma a\left(T^{0i}x^j+T^{0j}x^i\right)
d^Nx+H \mathcal I^{ij}-H \mathcal J^{ij}\,.
\label{eq:FLRW_second_moment_derivative}
\end{equation}
Substituting this expression into
Eq.~(\ref{eq:FLRW_boundary_tensor}), the explicit
terms involving $H$ cancel, leaving
\begin{equation}
\mathcal B^{ij}
=\int_\Sigma a\left(T^{0i}x^j+T^{0j}x^i\right)
d^Nx\,.
\label{eq:FLRW_boundary_momentum}
\end{equation}
Thus, $\mathcal B^{ij}$ is the symmetrized first moment of the physical momentum density, $aT^{0i}$. This expression has the same form as that obtained for $\dot{\mathcal{I}}^{ij}$ in Minkowski spacetime [Eq.~\eqref{Minkowski_flux}]. We can therefore establish sufficient conditions for the cosmological tensor virial theorem using an argument analogous to that presented in Section~\ref{VI}.

The dominant energy condition implies that the
magnitude of the physical momentum density is bounded
by the energy density,
\begin{equation}
a\sqrt{\delta_{ij}T^{0i}T^{0j}}\leq\rho\,.\label{dominant}
\end{equation}
In particular, $|aT^{0i}|\leq\rho$ for each spatial
component. Hence, if the system remains confined
within a physical distance $R$ from the origin,
Eq.~\eqref{eq:FLRW_boundary_momentum}  implies
\begin{align}
|\mathcal B^{ij}|
&\leq\int_\Sigma a
\left(|T^{0i}||x^j|+|T^{0j}||x^i|\right)d^Nx
\nonumber\\
&\leq 2R\int_\Sigma \rho\,d^Nx
\nonumber\\
&=2RE(t)\,.
\label{eq:FLRW_boundary_bound}
\end{align}
Unlike in Minkowski spacetime, however, the total energy $E(t)$ is not, in general, conserved [see~Eq. \eqref{eq:FLRW_energy_evolution}]. If it remains bounded throughout the evolution, with $E(t)\leq E_{\max}$, then
\begin{equation}
|\mathcal B^{ij}|\leq 2RE_{\rm max}\,.
\end{equation}
The time-averaged cosmological tensor virial
identity [Eq.~(\ref{eq:FLRW_averaged_virial_identity})]
therefore implies
\begin{align}
\left|\left\langle
a^2\int_\Sigma T^{ij}\,d^Nx
\right\rangle\right|
&\leq\frac{|\mathcal B^{ij}(t_0+\Delta t)|+|\mathcal B^{ij}(t_0)|}
{2\Delta t}
\nonumber\\
&\leq\frac{2RE_{\rm max}}{\Delta t}\,.
\label{eq:FLRW_averaged_virial_bound}
\end{align}

Thus, for systems that remain confined to a fixed,
bounded physical region, have bounded total energy,
and satisfy the dominant energy condition, we obtain
the cosmological tensor virial theorem in the
long-time limit:
\begin{equation}
\lim_{\Delta t\to\infty}
\left\langle\int_\Sigma T^i{}_j\,d^Nx
\right\rangle=0\,.
\label{eq:FLRW_virial_theorem}
\end{equation}
This result holds without requiring stationarity
or periodicity and independently of the time
dependence of the Hubble parameter.

\subsection{Sufficient conditions for energy boundedness}

The cosmological tensor virial identity can be used 
to establish sufficient conditions for the boundedness
of the total energy. Taking the spatial trace of
Eq.~\eqref{eq:FLRW_virial_identity} and using
Eq.~\eqref{eq:FLRW_boundary_tensor}, we obtain
\begin{equation}
2\int_\Sigma {T^i}_i\,d^Nx
=\frac{d}{dt}\left(\delta_{ij}\mathcal B^{ij}\right)\,.
\label{p-brane_virial_identity}
\end{equation}
Combining this result with Eq.~\eqref{eq:FLRW_energy_evolution} yields
\begin{equation}
\frac{dE}{dt}
=-\frac{H}{2}\frac{d}{dt}
\left(\delta_{ij} \mathcal B^{ij}\right)\,.
\end{equation}
Defining
\begin{equation}
\mathcal{E}\equiv E+\frac{H}{2}\delta_{ij} \mathcal B^{ij}\,,
\end{equation}
we obtain
\begin{equation}
\frac{d\mathcal{E}}{dt}
=\frac{\dot H}{2}\delta_{ij} \mathcal B^{ij}\,.
\end{equation}
Hence, $\mathcal{E}$ is conserved if $H$ is constant,
even though the total energy $E$ is not, in general,
conserved. Using Eq.~\eqref{eq:FLRW_boundary_momentum}, we can write
\begin{equation}
\mathcal{E}
=E+H\int_\Sigma aT^{0i}x_i\,d^Nx\,,
\end{equation}
and
\begin{equation}
\frac{d\mathcal{E}}{dt}
=\dot H\int_\Sigma aT^{0i}x_i\,d^Nx\,,
\end{equation}
where $x_i=\delta_{ij}x^j$.

If the dominant energy condition holds and the system
remains confined within a physical distance $R$ from
the origin, the Cauchy-Schwarz inequality and
Eq.~\eqref{dominant} imply
\begin{align}
\left|\int_\Sigma aT^{0i}x_i\,d^Nx\right|
&\leq \int_\Sigma
a\sqrt{\delta_{ij}T^{0i}T^{0j}}
\sqrt{\delta_{k\ell}x^kx^\ell}\,d^Nx
\nonumber\\
&\leq RE\,.
\end{align}
It follows that
\begin{equation}
(1-|H|R)E\leq\mathcal{E}\leq(1+|H|R)E \label{epsilon}
\end{equation}
and
\begin{equation}
\left|\frac{d\mathcal{E}}{dt}\right|
\leq |\dot H|RE\,.
\end{equation}

Consider first the case of a constant Hubble parameter.
Since $\mathcal{E}$ is conserved, if $|H|R<1$, the
total energy satisfies
\begin{equation}
E(t)\leq\frac{\mathcal{E}}{1-|H|R}\,.
\end{equation}
Thus, in a de Sitter spacetime, finite initial energy,
the dominant energy condition, and confinement within
a fixed physical radius $R<|H|^{-1}$ are sufficient
to ensure that the total energy remains bounded
throughout the evolution.

More generally, consider a time-dependent Hubble
parameter satisfying $|H(t)|R\leq\alpha<1$ for all
$t\geq t_0$, where $\alpha$ is a constant. In this case,
\begin{equation}
E\leq\frac{\mathcal{E}}{1-\alpha}
\end{equation}
and therefore
\begin{equation}
\left|\frac{d\mathcal{E}}{dt}\right|
\leq\frac{R|\dot H|}{1-\alpha}\mathcal{E}\,.
\end{equation}
Integrating this inequality yields
\begin{equation}
\mathcal{E}(t)\leq\mathcal{E}(t_0)
\exp\left[
\frac{R}{1-\alpha}
\int_{t_0}^{t}|\dot H(t')|\,dt'
\right]\,.
\end{equation}

Consequently, the total energy satisfies
\begin{equation}
E(t)\leq\frac{\mathcal{E}(t_0)}{1-\alpha}
\exp\left[
\frac{R}{1-\alpha}
\int_{t_0}^{t}|\dot H(t')|\,dt'
\right]\,.
\end{equation}
Under these assumptions, the total energy remains
bounded if
\begin{equation}
\int_{t_0}^{\infty}|\dot H(t)|\,dt<\infty\,.
\end{equation}
This condition is satisfied, in particular, if the
Hubble parameter is bounded and monotonic for
$t\geq t_0$, as in standard expanding $\Lambda$CDM
cosmology.

Under these conditions, the cosmological tensor
virial theorem holds without the need to impose
an independent upper bound on the total energy.

\section{Application to spherical Nambu-Goto $p$-branes}

In this section, we apply the cosmological tensor
virial identity to spherical Nambu-Goto $p$-branes
in an $(N+1)$-dimensional FLRW spacetime, verifying
its consistency with their equations of motion.
We then consider periodic, stationary, and
asymptotically frozen configurations to illustrate
the physical implications of the corresponding
virial theorem.

\subsection{Nambu-Goto $p$-branes}

Consider a Nambu-Goto $p$-brane in an
$(N+1)$-dimensional spacetime, described by the action
\begin{equation}
S=-\mu\int d^{p+1} \zeta \sqrt{-\det(h_{ab})} \,,
\label{action}
\end{equation}
where $\mu$ is the brane tension (energy per unit
proper $p$-dimensional volume) and $\zeta^a$ ($a=0,1,\ldots,p$)
are coordinates on the $(p+1)$-dimensional
worldvolume.
The induced metric is given by
\begin{equation}
h_{ab} = g_{\alpha\beta}\, X^\alpha_{,a}  X^\beta_{,b}\,,
\label{h_ab}
\end{equation}
where $g_{\alpha\beta}$ is the metric of the background spacetime (with $N > p$), $X^\alpha(\zeta)$ specifies the embedding of the brane, and a comma denotes partial differentiation with respect to the worldvolume coordinates ($X^\alpha_{,a} \equiv \partial X^\alpha / \partial \zeta^a$).

Varying the action \eqref{action} with respect to the background spacetime metric $g_{\alpha\beta}$ yields the energy-momentum tensor of the $p$-brane:
\begin{eqnarray}
&&T^{\alpha \beta}= \frac{2}{\sqrt {-g}}  \frac{\delta S}{\delta g_{\alpha \beta}} \label{EMtensor} \\
&=& -\frac{\mu}{\sqrt {-g}} \int  \sqrt{-h}  h^{ab} X^\alpha_{,a} X^\beta_{,b}    \delta^{(N+1)} \left[X^\sigma - X^\sigma (\zeta)\right]d^{p+1} \zeta \nonumber\,,
\end{eqnarray}
where $g \equiv \det(g_{\alpha\beta})$, $h \equiv \det(h_{ab})$, $h^{ab}$ is the inverse induced metric satisfying $h^{ab} h_{bc}={\delta^a}_c$, and $\delta^{(N+1)}$ denotes the coordinate Dirac delta distribution in $N+1$ dimensions.

\subsection{Spherical $p$-branes in FLRW spacetimes}

We now consider a spherical Nambu-Goto $p$-brane ($1\leq p<N$) in an $(N+1)$-dimensional FLRW spacetime. The brane
is embedded in a $(p+1)$-dimensional spatial
subspace, with the remaining $N-p-1$ spatial
coordinates fixed at zero. Let $\mathfrak q(t)$ denote its
comoving radius and $v=a\dot {\mathfrak q}$ its radial peculiar
velocity. Using Eq.~\eqref{h_ab}, the induced metric takes the form
\begin{eqnarray}
h_{ab}=\begin{pmatrix}-1+v^2 & 0 & \cdots & 0 \\
0 & a^2\mathfrak{q}^2 & \cdots & 0\\ 
\vdots & \vdots & \ddots & \vdots\\
0 & 0 & \cdots & a^2\mathfrak{q}^2 \mathcal{G}_{pp}
\end{pmatrix}\,,
\end{eqnarray}
where $t$ and the $p$ angular coordinates
parametrize the worldvolume, and $ \mathcal{G}_{kk}$
denotes the corresponding diagonal component
of the metric on the unit $p$-sphere.
In particular, $h_{00}=-1+a^2\dot {\mathfrak q}^2=-1+v^2$.

The energy-momentum tensor of the $p$-brane [Eq. \eqref{EMtensor}] is given by the expression:
\begin{eqnarray}
T^{\alpha \beta}
&=&-\frac{\mu}{\gamma a^{N-p}} h^{ab}X^\alpha_{,a} X^\beta_{,b}\delta (q-\mathfrak{q})\delta^{(N-p-1)}({\vec q}_z\,) \nonumber\\
&=&-\frac{\mu}{\gamma}h^{ab}X^\alpha_{,a} X^\beta_{,b}\delta (r-\mathfrak{r})\delta^{(N-p-1)}(\vec z\,)\,,
\label{EMT_p_brane}
\end{eqnarray}
where $\gamma\equiv(1-v^2)^{-1/2}$ is the Lorentz
factor, $q$ and $r=aq$ are the comoving and physical
radial coordinates, respectively, and
$\mathfrak r(t)=a\mathfrak q(t)$ is the physical radius of
the $p$-brane. The vectors $\vec q_z$ and
$\vec z=a\vec q_z$ denote the comoving and physical
coordinates in the remaining $N-p-1$ transverse
spatial dimensions, respectively, with the brane
localized at $\vec z=a \vec q_z=\vec 0$.
In obtaining the second equality, we have used
$\delta(q-\mathfrak q)=a\delta(r-\mathfrak r)$ and
$\delta^{(N-p-1)}(\vec q_z)
=a^{N-p-1}\delta^{(N-p-1)}(\vec z\, )$. To evaluate the cosmological tensor virial identity,
we need the energy density $\rho\equiv-{T^0}_0$
and the trace of the energy-momentum tensor,
$T\equiv {T^\alpha}_\alpha=-\rho+{T^i}_i$:
\begin{eqnarray}
\rho&=& -\frac{\mu}{\gamma}h^{00}X^0_{,0} X^0_{,0}\delta (r-\mathfrak{r})\delta^{(N-p-1)}(\vec z\,)\nonumber \\
&=&\mu\gamma \delta (r-\mathfrak{r})\delta^{(N-p-1)}(\vec z\,)\,,\label{EMT_p_brane_T00} \\
T&=&-\frac{\mu}{\gamma}h^{ab}X^\alpha_{,a} X^\beta_{,b}g_{\alpha\beta}\delta (r-\mathfrak{r})\delta^{(N-p-1)}(\vec z\,)\nonumber \\
&=&-\frac{\mu}{\gamma}(p+1) \delta (r-\mathfrak{r})\delta^{(N-p-1)}(\vec z\,)\,. \label{EMT_p_brane_trace}
\end{eqnarray}

\subsection{Cosmological tensor virial identity and
equations of motion}

Taking the spatial trace of the cosmological tensor
virial identity [Eq.~\eqref{eq:FLRW_virial_identity}], integrating over the angular and transverse coordinates, and canceling the common angular factor, we obtain
\begin{eqnarray}
&&2\int {T^{i}}_i r^{p}dr =2\int(T+\rho) r^{p}dr\\
&=&\frac{d}{dt}\left[\left(\frac{d}{dt}-H\right)\int \rho r^{p+2}dr+H\int T r^{p+2}dr\right] \nonumber\,,
\end{eqnarray}
where the radial integration extends over an
interval containing the physical radius $\mathfrak{r}(t)$ of the brane. Inserting the explicit expressions for $\rho$ and $T$
from Eqs. \eqref{EMT_p_brane_T00} and \eqref{EMT_p_brane_trace}, the spatial integration simply evaluates the delta functions at $r=\mathfrak{r}$, resulting in the equation:
\begin{eqnarray}
&&2 \gamma\left((p+1)v^2 - p\right) \mathfrak{r}^{p} \label{EM_0}\\ &=&\frac{d}{dt}\left[\left(\frac{d}{dt}-H\right)(\gamma \mathfrak{r}^{p+2})-\frac{(p+1)H}{\gamma} \mathfrak{r}^{p+2}\right] \nonumber\,.
\end{eqnarray} 
Expanding the time derivatives in Eq.~\eqref{EM_0}
and substituting $\dot{\mathfrak{r}} = H\mathfrak{r} + v$, we obtain
\begin{equation}
   \frac{d}{dt}\left[\gamma v \mathfrak{r}^{p+1} \mathcal{F}\right] + 2\gamma \mathfrak{r}^p \mathcal{F}=0 \,, \label{EM_1}
\end{equation}
where
\begin{equation}
    \mathcal{F}=\gamma^2 \mathfrak{r} \frac{dv}{dt} + (p+1)vH\mathfrak{r} + p\,.
\end{equation}

Equation~\eqref{EM_1} is satisfied if $\mathcal{F}=0$,
which yields the standard equation of motion for
a spherical Nambu-Goto $p$-brane,
\begin{equation}
\frac{dv}{dt} = (1-v^2)\left[-\frac{p}{\mathfrak{r}}-(p+1)vH\right] \,.
\label{EM_dvdt}
\end{equation}
Taking into account that $\dot {\mathfrak r}=H \mathfrak r+v$, Eq.~\eqref{EM_dvdt} can be written as
\begin{equation}
    \frac{d}{dt}(\gamma \mathfrak{r}^{p+1}v)=\gamma \left((p+1)v^2-p\right)\mathfrak{r}^{p}\,, \label{p-brane_periodic_2}
\end{equation}
Equation~\eqref{p-brane_periodic_2} can also be obtained directly from
the spatial trace of the cosmological tensor virial
identity [Eq.~\eqref{p-brane_virial_identity}], using
$\delta_{ij} \mathcal B^{ij}=2\Omega_p\mu\gamma\mathfrak r^{p+1}v$,
where $\Omega_p$ is the area of the unit $p$-sphere.

\subsection{Periodic and stationary configurations in de Sitter spacetime}

A de Sitter background ($H={\rm const.}>0$)
admits periodic solutions within the idealized
Nambu-Goto description of spherical $p$-branes
~\cite{Avelino_2009}. These solutions allow us to examine the implications of the cosmological tensor virial theorem for the time-averaged integrated pressure.

For a periodic solution, averaging Eq.~\eqref{p-brane_periodic_2} over one complete period yields
\begin{equation}
\left\langle\gamma\left((p+1)v^2 - p\right) \mathfrak{r}^{p} \right\rangle = 0\,.
\end{equation}
and therefore
\begin{equation}
    \frac{\langle\gamma v^2\mathfrak{r}^{p} \rangle}{\langle\gamma \mathfrak{r}^{p} \rangle}=\frac{p}{p+1}\,.
    \label{v^2weighted}
\end{equation}
Thus, the energy-weighted time average of the
squared peculiar velocity is equal to $p/(p+1)$.

To relate this result to the cosmological
tensor virial theorem, we define the
spatially integrated pressure as
\begin{equation}
\mathcal P\equiv
\frac{1}{N}\int_\Sigma T^i{}_i\,d^Nx\,.
\end{equation}
For a spherical $p$-brane, the expressions
for the energy-momentum tensor yield
\begin{equation}
\mathcal P=
\frac{\Omega_p\mu}{N}
\gamma \mathfrak{r}^p\left[(p+1)v^2-p\right]\,.
\end{equation}
Consequently, the weighted
average relation derived above implies
\begin{equation}
\langle\mathcal P\rangle=0\,.
\end{equation}
This confirms the prediction of the cosmological
tensor virial theorem: although the instantaneous
integrated pressure generally oscillates between
positive and negative values, its average over
a complete period vanishes.

Another interesting solution is a stationary
spherical $p$-brane in a de Sitter background.
Such a configuration has a constant physical
radius and peculiar velocity, while $H$ remains constant.
Equation~\eqref{EM_dvdt}, together with
$\dot {\mathfrak r}=H \mathfrak r +v=0$, then gives
\begin{equation}
v^2=H^2 {\mathfrak r}^2=\frac{p}{p+1}\,.
\end{equation}
The integrated pressure therefore vanishes
at all times,
\begin{equation}
\mathcal P=0\,.
\end{equation}

\subsection{Asymptotically frozen configurations in de Sitter spacetime}

It is also instructive to consider the opposite
regime in an expanding de Sitter background, in
which the physical radius of the $p$-brane is
much larger than the Hubble radius,
$\mathfrak{r} \gg H^{-1}$. When the curvature term is
negligible compared to the Hubble damping term,
Eq.~\eqref{EM_dvdt} reduces to
\begin{equation}
\frac{dv}{dt}\simeq
-(p+1)Hv(1-v^2),
\end{equation}
which implies
\begin{equation}
\gamma v\propto a^{-(p+1)}.
\end{equation}
This scaling holds only while the curvature term
remains negligible compared with Hubble damping.
At sufficiently late times, taking into account
that $v^2\ll 1$ and $\mathfrak{r}\propto a$, Eq.~\eqref{EM_dvdt} implies
\begin{equation}
v\propto a^{-1}\,.
\end{equation}
Thus, although the curvature term eventually
becomes relevant, the peculiar velocity still
approaches zero and the brane becomes
approximately frozen in comoving coordinates,
with $\dot {\mathfrak{r}}\simeq H \mathfrak{r}$.

The total energy of the spherical $p$-brane is
\begin{equation}
E=\Omega_p\mu\gamma \mathfrak{r}^p\,.
\end{equation}
The ratio of the integrated pressure to
the total energy is therefore
\begin{equation}
\frac{\mathcal P}{E}
=\frac{(p+1)v^2-p}{N}\,.
\end{equation}
In the frozen limit ($v\to0$), this gives
\begin{equation}
\frac{\mathcal P}{E}\longrightarrow
-\frac{p}{N}\,.
\end{equation}
In three spatial dimensions, the
corresponding values are $-1/3$ for
circular string loops ($p=1$) and
$-2/3$ for spherical domain walls ($p=2$).

Unlike the periodic and stationary configurations
considered above, a $p$-brane frozen in an
expanding de Sitter background has a physical
radius that grows approximately as $\mathfrak r\propto a$.
Its physical extent and total energy are therefore
unbounded. The sufficient conditions
established in Section~\ref{CTVI} for the vanishing of the time-averaged integrated pressure are
consequently not satisfied. The negative
integrated pressure obtained in this limit is
thus consistent with the cosmological tensor
virial theorem.

These examples illustrate the distinction between
configurations satisfying the cosmological tensor
virial theorem, for which the integrated pressure
vanishes either instantaneously or upon temporal
averaging, and asymptotically frozen configurations,
for which a negative integrated pressure may persist.

\section{Conclusions}

In this work, we have generalized the relativistic tensor virial identity to spatially flat FLRW spacetimes, accounting for the effects of cosmological expansion on the dynamics
of spatially localized systems. The resulting identity relates the integrated spatial stresses to the evolution of the second moment of the energy density and the second moment of the trace of the energy-momentum tensor. It provides a general framework for describing the balance of stresses in relativistic systems evolving in a cosmological background, recovering the familiar Minkowski result in the limit of a vanishing Hubble parameter.

By averaging the cosmological tensor virial identity
over time, we have established sufficient conditions
for the vanishing of the time-averaged integrated spatial stresses. In particular, the corresponding virial theorem holds in the long-time limit for systems that remain confined within a fixed, bounded physical region, have bounded total energy, and satisfy the dominant energy condition, without requiring stationarity or periodicity. Our results thus extend the relativistic tensor virial theorem from Minkowski to spatially flat FLRW spacetimes. We have further shown that, under suitable
conditions on the evolution of the Hubble parameter
and the physical extent of the system, the boundedness of the total energy follows from finite initial energy and the dominant energy condition. These conditions can be satisfied not only in a de Sitter background but also in more general cosmological backgrounds, including standard $\Lambda$CDM cosmology.

As an application, we have investigated spherical
Nambu-Goto $p$-branes in an FLRW background. We have shown that their equations of motion are consistent with the cosmological tensor virial identity and examined the implications of the corresponding virial theorem in a de Sitter background. For periodic solutions, we have shown that the time-averaged integrated pressure vanishes and derived the corresponding exact relation for the energy-weighted mean squared peculiar velocity. We have also shown that the integrated pressure of stationary configurations vanishes at every instant,
despite their nonzero peculiar velocity relative
to the cosmological expansion.

A qualitatively different behavior arises for
$p$-branes that become approximately frozen in
comoving coordinates. In this regime, their peculiar
velocities decay while their physical size 
grows with the expansion of the Universe. Such configurations retain a negative integrated
pressure, with an asymptotic equation of state
parameter determined by the dimensionality of
the brane and that of the surrounding space. This does not contradict the cosmological virial theorem, since their physical extent is not bounded and the sufficient conditions for the vanishing of
the time-averaged integrated stresses are no
longer satisfied.

These results highlight the importance of
distinguishing between configurations that remain
spatially localized and those whose physical extent
grows with the cosmological background. Although
internal relativistic stresses can be substantial
and time dependent, the cosmological tensor virial
theorem establishes sufficient conditions under
which their spatial integrals vanish upon temporal
averaging. In particular, the internal dynamics of
systems with negligible self-gravity satisfying
the cosmological tensor virial theorem cannot
generate the sustained negative pressure required to account
for dark energy.

\acknowledgments
We thank our colleagues of the Cosmology group at Instituto de Astrofísica e Ciências do Espaço for enlightening discussions and acknowledge the support by Fundação para a Ciência e a Tecnologia (FCT) under the research grant UID/04434/2025 (DOI 10.54499/UID/04434/2025). S. R. P. also acknowledges the support by Fundação para a Ciência e a Tecnologia (FCT) through the grant No. 2025.03891.BD.
\bibliography{article}
\end{document}